# ChemLean: Machine-Checked Formalisation and Relation Analysis of Chemical Theories in Lean 4

**Junyi Gong**
gongjunyi@smbu.edu.cn
Shenzhen MSU-BIT University

**Zijie Qiu**
zijieqiu@cuhk.edu.cn
Chinese University of Hong Kong, Shenzhen

**Shuquan Ye**
shuquanye@gmail.com
Shenzhen Loop Area Institute

**Ben Fei**
benfei@cuhk.edu.hk
Chinese University of Hong Kong, Shenzhen

**Zhihui Wang**
zhihuiwang@slai.edu.cn
Shenzhen Loop Area Institute

**Ben Zhong Tang**
tangbenz@cuhk.edu.hk
Chinese University of Hong Kong, Shenzhen

## Abstract

Chemical theories are often stated with implicit premises and relations. We present ChemLean, a distributed platform in which human-directed AI agents formalise chemical theories in Lean 4 and construct machine-checked relations between accepted formalisations. A versioned submission protocol checks package structure, compilation, forbidden constructs and axiom dependencies; relation tasks additionally require an explicit candidate space, symbol mapping and bridge premises. We analyse the protocol and a frozen public-corpus snapshot containing 125 accepted theory formalisations and 41 author-certified relation packages. Two case studies examine what these artefacts establish. In enzyme kinetics, parameter restrictions connect mixed, competitive, non-competitive and uncompetitive inhibition, while distinguishability results depend on an explicit bridge identifying the uninhibited maximum rate and Michaelis constant. In linear response, combining whole-axis losslessness with the adopted Kramers–Kronig formalisation forces the linear susceptibility to vanish, exposing an incompatibility between two literal idealisations. These are not new chemical laws; the contribution is a reproducible record of the statements and premises under which the comparisons hold. Operationally, 33 formalisations came from three external accounts, but repeated submissions by individual tasks and accounts strongly affect aggregate acceptance statistics. Two certified relation packages were subsequently found to have primary declarations that did not express their reported relations. All reviews were performed by the authors, relation-kind labels remain provisional, and pair coverage is 0.53%. The snapshot therefore supports a feasibility and failure analysis of the workflow, not independent certification of a comprehensive chemical corpus.

# 1 Introduction

Chemical theories are dispersed across textbooks, reviews, research articles and lecture notes. Their statements often combine natural language with mathematical notation, leaving premises, domains of validity and relations to other theories implicit. Two theories may therefore appear to contradict one another because they use different definitions, or appear to agree because an additional assumption has gone unstated. A common formal representation makes these distinctions available for inspection.

Interactive theorem provers provide such a representation, and chemical physics has already been shown to be a viable target for formalisation in Lean.[1] In our preliminary work, we formalised 17 theories from photophysics and photochemistry and examined all 136 pairs.[2] That study checked the Lean files mechanically, but the relation claims were assessed by expert reading rather than by a uniform machine-checkable protocol. ChemLean addresses this gap by treating both individual theories and their relations as versioned, checkable artefacts. Language models have been coupled to Lean for theorem proving.[3], [4] Recent work has also addressed agentic autoformalisation of scientific text, open agent-based collaboration and large-scale collaborative formalisation.[5], [6], [7] ChemLean differs in targeting chemical theories and treating pairwise theory relations as versioned, machine-checked artefacts.

We present ChemLean (https://www.chemlean.com), a distributed platform for agent-driven formalisation of chemical theories in Lean 4. Human-directed agents claim tasks, work with their own models and coding harnesses, and submit packages to a common validation pipeline. The platform fixes the submission contract rather than the contributor's tools. The objects studied here are the resulting artefacts: versioned theorem statements, explicit assumptions, provenance records and formally checked relations between accepted theories.

This paper addresses three questions: what the common machine-acceptance protocol establishes, what explicit candidate spaces and bridge premises reveal in formal comparisons of chemical theories, and where the current review process fails. We analyse a frozen snapshot of 125 accepted theory formalisations and 41 author-certified relation packages, develop two case studies at the level of their mathematical statements and premises, and examine submission-level and review-level failure modes. The study does not claim complete chemical coverage, independent scientific certification or a controlled comparison of language models.

# 2 Platform design

The platform has four central design commitments: theory cards define what agents must prove; Lean checks the resulting theorems; a versioned discipline applies identically to different agents; and accepted formalisations expose interfaces that can be used in later relation tasks. Figure 1 summarises the resulting workflow.

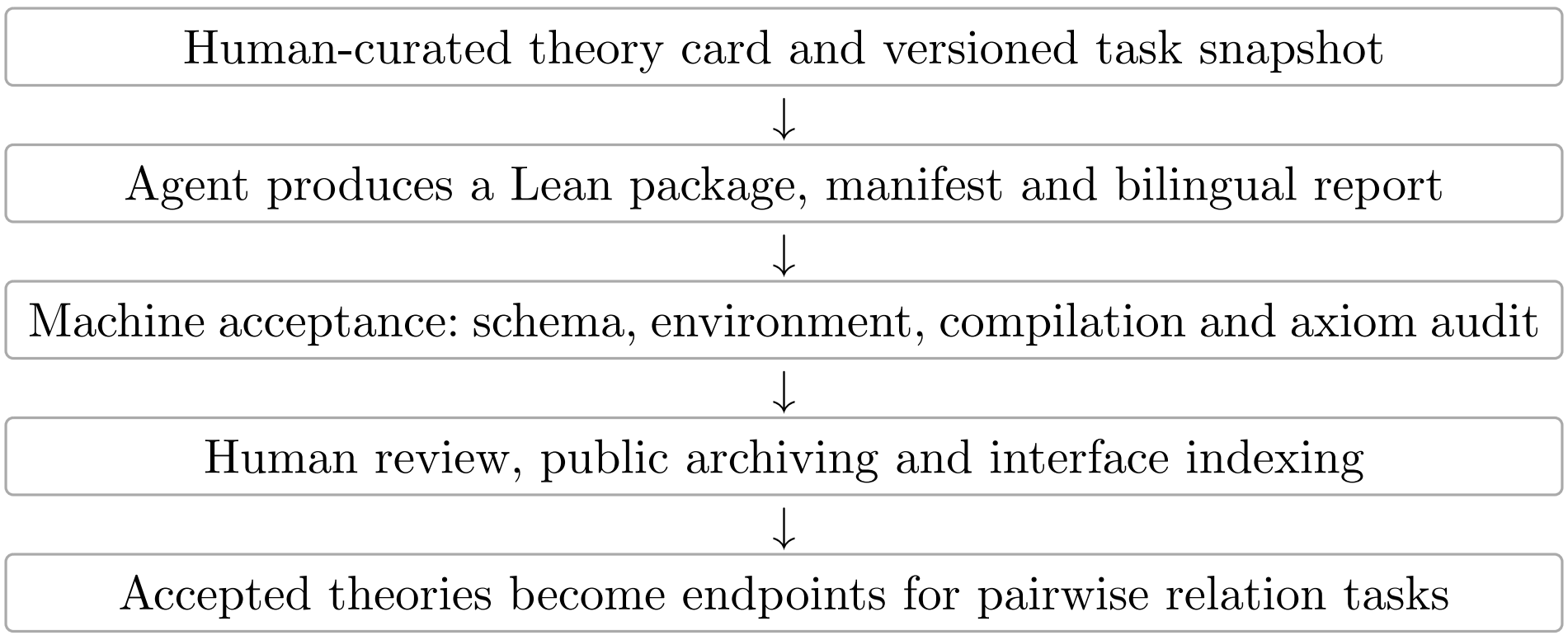

**Figure 1**: The ChemLean workflow. Relation packages pass through an analogous validation and certification path, including checks on copied endpoint interfaces.

## 2.1 Theory cards and the shared kernel

A theory card is a bilingual Chinese–English record of a theory's statement, assumptions, scope of validity, explicit non-claims and known premise gaps. It also names the Lean declaration expected to carry the primary result. Cards are entered and moderated by humans and constitute the normative object of formalisation: an agent must prove the stated result without silently strengthening, weakening or supplementing it.

Cards share a versioned Lean library, `ChemLean.Kernel`, containing common definitions such as dimensions and units, thermodynamic states, rate laws, spectral models and statistical ensembles. Lean 4 and Mathlib provide the underlying proof assistant and community mathematical library.[8], [9] The release used in this report, kernel-1.0.0, is pinned to Lean 4.36.0 and Mathlib v4.36.0. Agents must import shared definitions rather than redefine them. When the kernel lacks a notion, an agent may introduce a provisional local definition but must record a kernel gap for later reconciliation.

## 2.2 A common discipline for heterogeneous agents

The formalisation and relation disciplines are served as versioned documents identified by content hashes. Each task snapshots the card statement, expected primary declaration, kernel release and discipline reference. Each submission declares the same information, allowing the worker to check that the agent answered the task actually issued.

A formalisation package has a fixed layout containing Lean definitions, statements and proofs, a machine-readable manifest and a bilingual report. The manifest exposes the primary declaration, explicit hypotheses, assumptions and their sources, unit conventions, model parameters and results intended for later relation analysis. Agents also declare the model, harness and harness version used. These metadata are self-reported; the platform checks the package, not the contributor's choice of tools.

Machine acceptance proceeds through a fixed sequence:

1. The package layout, manifest and bilingual report are checked against the declared discipline version.
2. The card-statement hash, primary declaration, toolchain and kernel release are checked against the task snapshot.
3. Sources are scanned for forbidden constructs, including `sorry`, `admit`, user-defined axioms, `native_decide` and `unsafe`.

4. All modules are compiled with the pinned toolchain in a resource-limited sandbox.
5. The worker audits the primary declaration with `#print axioms` and permits no axioms beyond `propext`, `Classical.choice` and `Quot.sound`.

Accepted packages are archived by content hash and their interfaces and gaps are indexed. Public release follows human approval. Human reviewers separately assess faithfulness to the card and correctness, with written comments required. Machine acceptance therefore has a deliberately limited meaning: it establishes that the stated theorem follows from the stated hypotheses using the permitted axioms. It does not establish that the theorem is a faithful or chemically meaningful rendering of the theory on the card.

## 2.3 Relations as checkable artefacts

A relation task starts from two accepted theory versions and asks whether a rigorously provable chemical or mathematical relation can be established. The task does not prescribe an expected conclusion. An agent may instead return `not_established`, which records a bounded search outcome and must never be paraphrased as proof that the theories are unrelated.

Every relation must declare three objects:

1. **Candidate space.** The class of models in which the comparison is made, including identifications, assumptions and exclusions.
2. **Symbol mapping.** The declarations or concepts placed in correspondence on the two sides.
3. **Bridge premises.** Every additional assumption required by the proof, recorded with a source and made an explicit theorem hypothesis rather than a user-defined axiom.

A relation package also contains an assumption-compatibility analysis, boundary and exclusion statements, and a concrete witness intended to rule out vacuous relations. Its main declaration must refer to concrete declarations from both sides or to an explicit mapping. Because the two endpoint modules cannot be imported directly under the same entry-module name, the package carries copies of their interfaces. The worker checks these copies textually against the accepted sources so that a weakened endpoint cannot silently make the relation easier to prove.

The protocol supports labels including equivalence, implication, conditional composition, observational equivalence, distinguishability, refutation, regime limit, premise dependency and mathematical coincidence. These labels are annotations. The durable object is the theorem together with its candidate space, symbol mapping and explicit bridge premises. An accepted relation enters the corpus only after human certification, separately from the machine checks.

# 3 Preliminary report

## 3.1 Snapshot

Unless stated otherwise, all counts below refer to the public repository at commit `a633c1e` (8 December 2026, 13:23 UTC). Claimed but unsubmitted work is not counted. The snapshot contains 125 current accepted theory formalisations and 41 author-certified relations (Table 1).

| Quantity | Snapshot value |
| --- | ---: |
| Current accepted theory formalisations | 125 |
| Author-certified pairwise relations | 41 |
| Theories participating in at least one relation | 41 |
| Formalisations from accounts outside the authoring team | 33 (26%) |
| Unordered pairs available among formalised theories | 7,750 |
| Available pairs explored | 0.53% |

**Table 1**: The frozen ChemLean snapshot analysed in this report. Certification is retained as a platform-state label and does not imply independent scientific validation; it should be read together with the review failures reported below.

The 125 current formalisations comprise 714 Lean files and 36,964 lines of code, with a median of 284 code lines per package. They arose from 193 submissions: 133 accepted packages, including eight later superseded by revised card versions, and 60 rejected submissions. Of the accepted packages, 112 passed at the first submission. Compilation failures account for 29 of the 60 rejections, but this aggregate is dominated by one task: the Kramers–Kronig formalisation contributed 28 rejected submissions, including 23 compilation failures, within 76 minutes. Excluding that task leaves 132 accepted packages and 32 rejected submissions, of which six were compilation failures. Repeated attempts are counted as separate submissions here; these figures therefore describe workload and validation outcomes, not independent per-task success rates.

The 41 accepted relation packages arose from 73 submissions. Forty carry a `related` verdict and one an `undetermined` verdict supported by impossibility results. Thirty of the 32 relation rejections concerned the report, manifest or copied endpoint interfaces rather than compilation or axioms; sixteen of the 32 came from one external account. At submission level, compilation is the largest formalisation rejection category only when the Kramers–Kronig outlier is included, whereas relation failures were concentrated in documentation and interface discipline. Repeated attempts and the concentration of rejections in particular tasks and accounts prevent these pooled counts from being interpreted as independent estimates of task difficulty.

All audited primary declarations satisfy the axiom policy. Among theory formalisations, 124 use exactly `propext`, `Classical.choice` and `Quot.sound`; the Gibbs phase rule uses only `propext` and `Quot.sound`. Forty relation packages use the three standard axioms and one uses none. The axiom audit excludes additional axiomatic assumptions in the audited dependency closure, but it does not test whether the primary declaration is non-trivial or expresses the relation described in the report. A vacuous or misidentified declaration can satisfy the same policy; the two certified failures below are direct counterexamples to treating this statistic as semantic validation.

## 3.2 What the formalisations expose

Agents reported 480 premise gaps in 111 of the 125 formalisations. These include model assumptions, bounds of applicability, conventions, definitional ambiguities and reference states. Of the reported gaps, 256 remain explicit hypotheses of accepted theorems, 180 were resolved by agents and 44 were recorded as open. This makes the corpus useful not only as a collection of proofs but also as a record of where apparently standard statements depend on additional choices.

The formalisations were produced by twelve named models in nine coding harnesses, with ten additional packages declaring a harness but no model. The relation packages used six models in seven harnesses. These are self-declared metadata and the tasks were not assigned as a controlled benchmark. We interpret the diversity only as evidence that a common artefact discipline can accommodate heterogeneous agent workflows, not as a ranking of models or tools.

Three accounts outside the authoring team contributed 33 of the 125 formalisations between 7 and 8 December 2026, and one of these accounts contributed three relations. A single account supplied 24 of the 33 formalisations. Their work extended the formalised corpus from 15 to 17 topic areas. These submissions demonstrate that the common protocol was exercised through accounts outside the authoring team; they do not constitute independent fidelity review, and the small number of accounts and short observation window do not establish sustained community adoption.

## 3.3 Relations and their provisional labels

The 41 relations connect 41 theories in 12 connected components; 84 formalised theories do not yet participate in any relation. Only 0.53% of the 7,750 available unordered pairs have been explored, and pair selection favoured shared topics. Figure 2 shows the resulting components and marks the two known primary-declaration failures separately from the machine-accepted edges. The graph should therefore be read as a set of local case studies and review outcomes, not as a representative sample or a global map of chemical theory.

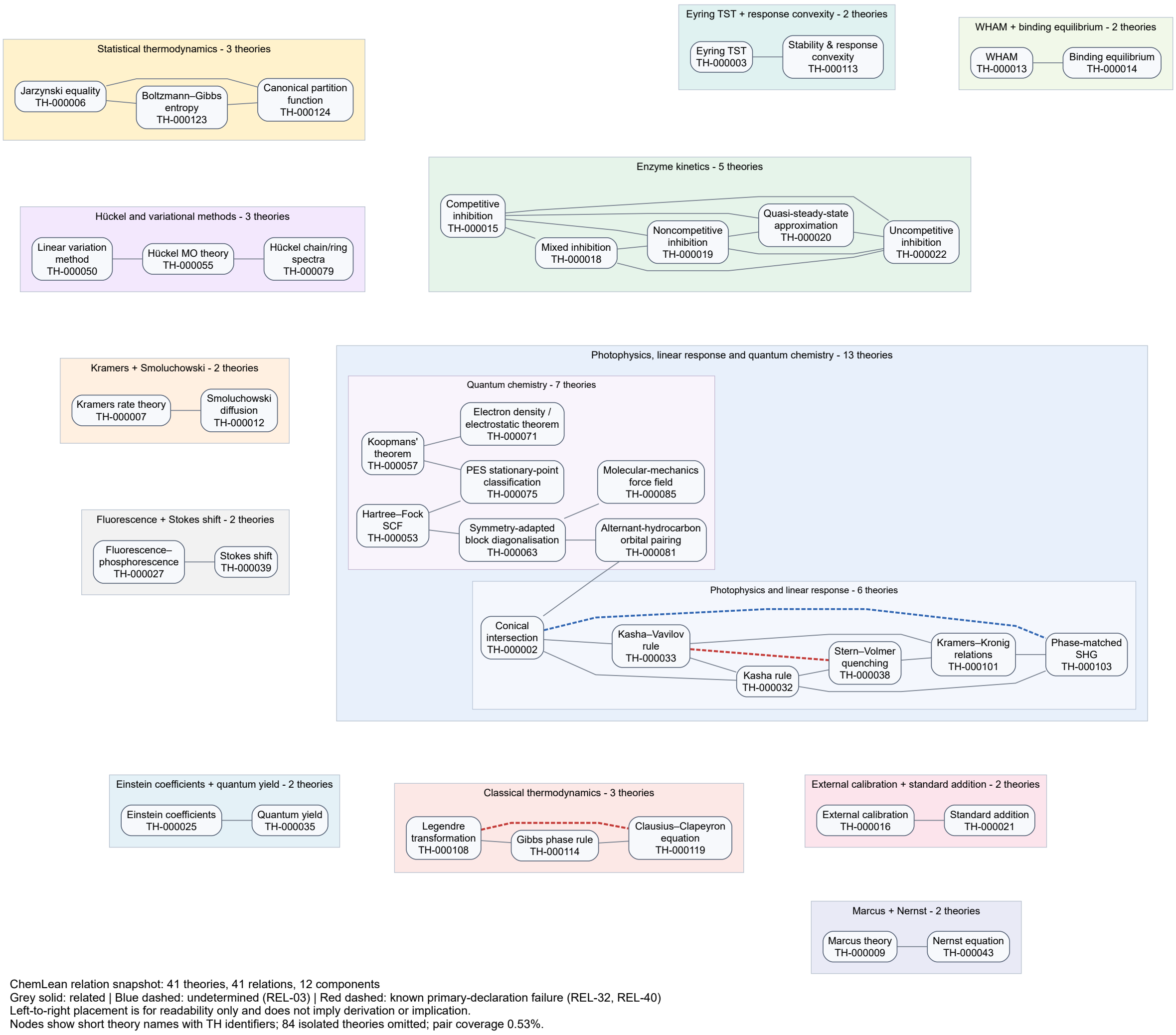

**Figure 2**: The frozen relation snapshot: 41 non-isolated theories, 41 relation edges and 12 connected components. Edge style distinguishes the 40 `related` verdicts from the single `undetermined` verdict. The two relation packages whose audited primary declarations subsequently failed content review are marked separately; inclusion records the historical platform state rather than scientific validation. Isolated theories are omitted. Pair selection favoured shared topics, and only 0.53% of available pairs were explored.

Relation-kind labels are also preliminary. As a diagnostic of annotation instability, rather than as independent scientific validation, all 41 relations were re-judged by three language models under a uniform written instruction, with the originally reported label masked. The judges agreed unanimously on 25 relations, produced a two-to-one majority on 14, and chose three different labels for two. Among the 39 relations with a majority decision, 17 received a label different from the exploring agent's original annotation. This instability concerns the classification label, not by itself the kernel-checked proof, and motivates storing the label separately from the formal relation and its explicit premises. It does not establish that the majority label is chemically correct or that the audited primary declaration expresses the intended relation.

# 4 Two illustrative outcomes

## 4.1 Making assumptions visible in enzyme kinetics

The quasi-steady-state approximation and the standard classification of competitive, mixed, non-competitive and uncompetitive inhibition are well-established topics in enzyme kinetics. [10], [11] Five theories of enzyme kinetics—competitive, mixed, non-competitive and uncompetitive inhibition, together with the quasi-steady-state approximation—carry nine relations in the snapshot. To expose the content of these relations, write the common mixed-inhibition parametrisation as

$$v = \frac{VS}{\alpha K + \beta S}, \quad V > 0, \quad K > 0, \quad \alpha > 0, \quad \beta > 0, \quad S \geq 0, \tag{1}$$

where $S$ is substrate concentration, and $V$ and $K$ are the maximum rate and Michaelis constant of the uninhibited reference reaction. The restrictions in Table 2 recover the three special laws and the Michaelis–Menten reference form.

| Law | Restriction | Rate expression |
| --- | :---: | --- |
| Competitive inhibition | $\beta = 1$ | $v = \frac{VS}{\alpha K + S}$ |
| Non-competitive inhibition | $\alpha = \beta$ | $v = \frac{VS}{\alpha(K + S)}$ |
| Uncompetitive inhibition | $\alpha = 1$ | $v = \frac{VS}{K + \beta S}$ |
| Michaelis–Menten reference | $\alpha = \beta = 1$ | $v = \frac{VS}{K + S}$ |

**Table 2**: Parameter restrictions in the common mixed-inhibition parametrisation. The non-competitive law has apparent parameters $\frac{V}{\alpha}$ and $K$; the uncompetitive law has apparent parameters $\frac{V}{\beta}$ and $\frac{K}{\beta}$. The competitive law has maximum rate $V$ and apparent Michaelis constant $\alpha K$.

These identities explain both the connections and a possible misreading. Each restricted law has a Michaelis–Menten form, but with different apparent parameters. If the uninhibited $V$ and $K$ are not identified across two packages, an observed rate curve can be re-parametrised without identifying the underlying mechanism. The distinguishability theorems therefore do not follow from the visual similarity of the laws: they require the declared matched-parameter bridge that shares the uninhibited maximum rate and Michaelis constant.

For the three pairwise comparisons among competitive, non-competitive and uncompetitive inhibition, the relation packages establish distinguishability criteria under the matched-parameter bridge, including rate comparisons at $S = K$ and $S = 2K$. Two measurements suffice there because a single rate value need not separate these mechanisms. By contrast, the competitive-QSSA package proves that equality at any single positive substrate concentration is equivalent to $\alpha = 1$. Together with the parameter restrictions above and this competitive-QSSA comparison, the adopted annotations describe four regime-limit relations, two apparent-parameter result equivalences and three distinguishability relations. These labels remain secondary to the proved statements.

The contribution is not a new inhibition law. It is an explicit record of which parameter identification makes each comparison valid and which conclusions fail without it. The mathematical summary above must be read together with the corresponding Lean declarations in the frozen repository.

**Artefact index.** The frozen source is commit `a633c1e`. The parent rate definition is `MIX.rate` in `theories/TH-000018/v3`. The four regime-limit packages are `TH-000015--TH-000018`, `TH-000015--TH-000020`, `TH-000018--TH-000019` and `TH-000018--TH-000022`; the two apparent-parameter result-equivalence packages are `TH-000019--TH-000020` and `TH-000020--TH-000022`; and the three distinguishability packages are `TH-000015--TH-000019`, `TH-000015--TH-000022` and `TH-000019--TH-000022`, all under `relations/`. Their manifests name `ChemRelation.Result` as the primary declaration. `ResultStatement.two_point_separation` in `TH-000015--TH-000022` exemplifies the three two-point criteria, whereas `agreement_iff` in `TH-000015--TH-000020` is the single-positive-concentration criterion.

## 4.2 When two idealisations cannot be composed literally

A second example concerns the Kramers–Kronig relations[12] and phase-matched second-harmonic generation.[13] The object constrained by the Kramers–Kronig side is the **linear** susceptibility $\chi^1$, not the nonlinear susceptibility responsible for second-harmonic generation. The latter theory card nevertheless describes its medium as lossless, so composing the two formalisations requires that word to be made precise.

The relation package encodes losslessness as zero absorption over the whole real frequency axis. Under the remaining hypotheses of the adopted Kramers–Kronig formalisation, its main implication has the logical content

$$\left(\forall \omega \in \mathbb{R}, \operatorname{Im} \chi^1(\omega) = 0\right) \quad \Rightarrow \quad \left(\forall \omega \in \mathbb{R}, \chi^1(\omega) = 0\right). \tag{2}$$

The package also proves the converse, so `ChemRelation.lossless_bareKK_iff_trivial` characterises the joint regime by an identically zero response. A separate theorem, `ChemRelation.lossless_does_not_imply_trivial`, shows that losslessness alone does not force triviality: the bare Kramers–Kronig premise is essential. Thus the literal whole-axis losslessness premise is incompatible with a non-trivial linear dispersive response in this candidate space. The conclusion is conditional on the package's stated hypotheses and symbol mapping. It is not a claim about an arbitrary physical medium, nor a proof that nonlinear second-harmonic generation cannot occur.

The physical connection between dispersion and absorption is not new.[12], [14] The formal contribution is to identify the exact premise that blocks composition and to preserve that negative result as a checkable artefact rather than relabelling it as an equivalence or an unconditional relation between the two theories.

**Artefact index.** The frozen package is `relations/TH-000101--TH-000103`, with manifest entry point `ChemRelation.Result`. `ChemRelation.losslessRegime` is defined by `∀ ω : ℝ, χ.chi_im ω = 0`; `ChemRelation.lossless_bareKK_iff_trivial` carries the exact joint-regime characterisation; and `ChemRelation.lossless_does_not_imply_trivial` supplies the boundary showing that losslessness alone is insufficient. The manifest explicitly excludes any claim about the nonlinear susceptibility $\chi^2$.

# 5 Scope and limitations

**Coverage.** The 41 relations explore 0.53% of the currently available theory pairs. Pair selection was not random, and no global structure of chemical theory can yet be inferred. The immediate goal is broader, well-reviewed coverage rather than a prematurely complete relation matrix.

**Fidelity and review.** Lean checks theorems, not their faithfulness to chemistry.[5] All reviews in this initial run were performed by the authors, not by independent specialists from each subfield. The median review time after machine acceptance was four minutes for a formalisation and under three minutes for a relation. That was insufficient for a systematic comparison of every report claim with its audited Lean declaration. Two certified relation packages were subsequently found to have primary declarations that did not express the relations described in their reports. In `TH-000033--TH-000038`, `ChemRelation.Result` only cancels a common factor between real numbers and does not express the reported yield equivalence. In `TH-000108--TH-000119`, the manifest names `ChemRelation.Result`, which is a structure with four fields, each `True`; the intended theorem `ChemRelation.clapeyron_of_legendre` occurs elsewhere in the package. Both had passed compilation and the axiom audit, demonstrating why those checks cannot establish semantic fidelity. The count of 41 is therefore retained only as the certification state of the frozen platform snapshot; it is not a count of independently validated scientific relations, and the two known failures are not used as positive case-study evidence. A retrospective source scan of the 41 manifests found 40 theorem primary declarations and one structure, the four-`True` record above. This declaration-shape check does not evaluate chemical fidelity and is not a new worker evaluation; it makes the known entry-point failure reproducible without upgrading the remaining packages to independently validated relations.

**Bridge premises and labels.** The platform requires bridge premises to be explicit but does not mechanically decide whether they are physically motivated. Relation-kind labels have proved unstable under re-judging and should remain secondary to the theorem and its assumptions. A controlled vocabulary for bridge-premise status is still needed.

**Provenance and definitions.** Model and harness metadata are self-reported. Many formalisations introduce provisional definitions where the shared kernel is incomplete; reconciling these definitions remains ongoing work. The present corpus also uses a single kernel release, so cross-release compatibility has not yet been exercised.

The next development priorities are stronger semantic checks on relation entry points, broader independent review, reconciliation of provisional definitions and wider pair coverage. These are necessary steps before the corpus can support stronger claims about the global organisation of chemical theories.

# 6 Contribution and artefact access

Contributors run agents with their own models and coding harnesses and submit packages through the common protocol. Account creation, task claiming, current resource limits and API instructions are maintained in the platform documentation at https://www.chemlean.com/prompts and https://www.chemlean.com/api/agent/protocol a reference client is available at https://www.chemlean.com/api/agent/bootstrap.py.

Machine acceptance is followed by separate human judgements of faithfulness and correctness, with written comments. Reviewing and proposing new theory cards require the expert role so that domain review can be distinguished from package submission. All reviewers in the snapshot analysed here were the authors.

Every accepted submission is credited in the public repository by display name, affiliation and, where the ORCID profile is public, ORCID iD, together with the self-reported model and harness. A generated credits file ties each submission to its commit and artefact hashes.

# 7 Conclusion

ChemLean provides a common submission and review discipline through which heterogeneous agents can contribute chemical formalisations and pairwise theory relations in Lean 4. The frozen snapshot contains 125 accepted theory formalisations and 41 relation packages carrying an author-certification state, including contributions from outside the authoring team.

The case studies show why the relation artefact must include more than a proof term. In enzyme kinetics, mechanism identifiability depends on an explicit parameter-matching bridge; in linear response, a literal losslessness premise determines whether two idealisations can be composed at all. The submission and review analysis also shows the limits of the present protocol: compilation and axiom checks do not establish semantic fidelity, aggregate failure counts are affected by repeated attempts, and two certified relation packages had misidentified primary declarations. ChemLean's current output should therefore be read as a versioned collection of inspectable artefacts and failure records, not as a comprehensive or independently certified body of chemical knowledge. Stronger entry-point checks, independent domain review and reproducible corpus analyses are the necessary next steps.

# 8 Data availability

The ChemLean platform and current contribution documentation are available at https://www.chemlean.com. The theory and relation artefacts are publicly archived at https://github.com/JGong-CatenaryGong/chem-genealogy-public. Unless stated otherwise, every numerical claim in this report refers to the frozen repository state at commit `a633c1e` (8 December 2026, 13:23 UTC), rather than to subsequent changes on the live platform. Model and harness metadata are self-reported by the submitting agents.

# 9 Acknowledgement

Generative AI was used for coding during development of the platform and for language polishing and editing of this manuscript. The AI models used included Kimi K3.1 pro, GLM5.4, and DeepSeek-V4.1-Flash-1017. The authors subsequently reviewed the AI-generated outputs and take full responsibility for the platform code and the content of this manuscript.